\documentclass[11pt]{amsart}

\usepackage[margin=1in]{geometry}
\usepackage{amsmath}
\usepackage{amsfonts}
\usepackage{amssymb}
\usepackage{algorithm}
\usepackage[noend]{algorithmic}
\usepackage{booktabs}
\usepackage{cite}
\usepackage{xcolor}
\usepackage{url}
\usepackage[colorlinks=true,linkcolor=blue,citecolor=blue,urlcolor=blue]{hyperref}

\newcommand{\field}[1][]{\mathbb{F}_{#1}}

\newcommand{\Aut}[2][]{\operatorname{Aut}_{#1}(#2)}

\newcommand{\matrixspace}[2]{{#2}^{#1}}
\newcommand{\tovector}{\mathfrak{v}}

\newcommand{\transpose}[1]{#1^{\mathtt{T}}}

\newcommand{\lclm}[1]{\left[#1\right]_\ell}
\newcommand{\lcrm}[1]{\left[#1\right]_r}
\newcommand{\gcrd}[1]{\left(#1\right)_r}
\newcommand{\gcld}[1]{\left(#1\right)_\ell}
\DeclareMathOperator{\weight}{w}

\theoremstyle{plain}
\newtheorem{theorem}{Theorem}
\newtheorem*{theorem*}{Theorem}
\newtheorem{proposition}[theorem]{Proposition}

\newtheorem*{corollary*}{Corollary}
\newtheorem{lemma}[theorem]{Lemma}

\theoremstyle{remark}
\newtheorem{remark}[theorem]{Remark}

\theoremstyle{definition}
\newtheorem{definition}[theorem]{Definition}

\begin{document}

\title[A McEliece cryptosystem supported by non-linear skew polynomials]{A McEliece cryptosystem supported by\\ non-linear skew polynomials}

\author{Jos\'{e} G\'{o}mez-Torrecillas}
\address{IMAG and Department of Algebra, University of Granada, Granada, Spain}
\email{gomezj@ugr.es}

\author{F. J. Lobillo}
\address{CITIC, IMAG and Department of Algebra, University of Granada, Granada, Spain}
\email{jlobillo@ugr.es}

\author{Gabriel Navarro}
\address{CITIC, IMAG and Department of Algebra, University of Granada, Granada, Spain}
\email{gnavarro@ugr.es}

\thanks{This research was partially supported by grant PID2023-149565NB-I00 funded by MICIU/AEI/ 10.13039/501100011033 and by FEDER, EU.}

\subjclass[2020]{16S36, 16Z05, 94B35, 94A60}
\keywords{Algebraic coding theory, decoding algorithm, Goppa codes, McEliece-type cryptosystem, skew polynomials}

\date{\today}

\begin{abstract}
Skew differential Goppa codes extend classical Goppa codes to rings of Ore polynomials, and their positions are given by \(P\)--independent points, that is, by linear polynomials. We introduce a wider family of codes whose positional polynomials may have arbitrary degree, replacing \(P\)--independence by left \(P\)--independence, a condition on the degree of their least common left multiple. We characterize this notion, determine the maximal length that can be reached with irreducible quadratic positional polynomials over finite fields, and count the monic irreducible quadratic skew polynomials. The codes are decoded by solving a non-commutative key equation with the left extended Euclidean algorithm. We give a criterion that detects whether its output is the error locator, and a procedure that recovers the locator otherwise. Finally, we use quadratic skew Goppa codes to design a Niederreiter-type key encapsulation mechanism, we describe the choice of parameters and the key generation, and we propose parameters for the NIST security categories 1, 3 and 5 according to the cost of information set decoding. We report experiments with these parameters on the search of positional polynomials and on the frequency of decoding failures.
\end{abstract}

\maketitle

\section{Introduction}

Code-based cryptography is one of the main families of public-key schemes expected to resist attacks by quantum computers \cite{Bernstein/Buchmann/Dahmen:2009}. Its origin is the cryptosystem proposed by McEliece \cite{McEliece:1978}, whose private key is a binary Goppa code equipped with an efficient decoding algorithm, and whose public key is a generator matrix of that code disguised as a random one. Niederreiter \cite{Niederreiter:1986} proposed an equivalent dual formulation based on parity check matrices and syndromes, which is the basis of most current implementations, including Classic McEliece \cite{ClassicMcEliece:2020}. The hidden algebraic structure of Goppa codes has withstood structural attacks for more than four decades, but the price to pay is the large size of the public keys. This has motivated many attempts to replace Goppa codes by other families with efficient decoding algorithms, and several of these proposals have been broken because the algebraic structure of the secret code can be recovered from the public key, as happened with generalized Reed--Solomon codes \cite{Sidelnikov/Shestakov:1992}.
Therefore, families of codes which keep the structure of Goppa codes while increasing the freedom in the choice of the secret parameters are of interest.

Ore polynomials \cite{Ore:1933}, whose instances with zero derivation are also called skew polynomials, provide a natural non-commutative framework for this purpose. In \cite{GLNskewGoppa} we introduced skew differential Goppa codes, defined by means of an invariant polynomial \(g\) in a ring of Ore polynomials \(R = L[x;\sigma,\partial]\) and a set of evaluation points \(\alpha_0, \dots, \alpha_{n-1} \in L^*\) which are \(P\)--independent in the sense of \cite{Lam/Leroy:1988b, Delenclos/Leroy:2007}. These codes extend classical Goppa codes, can be decoded by solving a non-commutative key equation with the left extended Euclidean algorithm, in the spirit of \cite{gln2017sugiyama}, and support a McEliece-type cryptosystem. See also \cite{Wang:2018} for a different non-commutative generalization of Goppa codes.

Equivalently, the codes in \cite{GLNskewGoppa} are built from the linear polynomials \(x - \alpha_0, \dots, x - \alpha_{n-1}\), and this restriction bounds their length. When \(L = \field[p^{dm}]\), \(\sigma\) is a power of the Frobenius automorphism and \(\partial = 0\), an argument similar to the proof of Theorem \ref{maxPindependent} shows that at most \((p^\delta - 1)\mu\) nonzero points are \(P\)--independent, where \(\mu\) is the order of \(\sigma\) and \(\field[p^\delta]\) is its fixed field, see \cite[Proposition 11]{GLNskewGoppa}. In this paper we remove this restriction and allow positional polynomials \(p_0, \dots, p_{n-1}\) of arbitrary degree. The role of \(P\)--independence is then played by the notion of left \(P\)--independence (Definition \ref{P-indep}), which requires the degree of \(\lclm{p_0, \dots, p_{n-1}}\) to be \(\sum_{i} \deg p_i\). For monic irreducible quadratic positional polynomials, Theorem \ref{maxPindependent} shows that the maximal length is \(\frac{p^{2\delta}-p^\delta}{2}\mu\), approximately \(p^\delta/2\) times the bound of the linear case. This relaxes the constraints between the length of the code and the size of the field extension when parameters are chosen for a cryptosystem.

The main contributions of this paper are the following.
\begin{itemize}
\item We introduce left \(P\)--independent sets of Ore polynomials of arbitrary degree and give several characterizations of this notion (Proposition \ref{Pindepequiv}). Over finite fields, we determine the maximal size of a left \(P\)--independent set of irreducible quadratic polynomials (Theorem \ref{maxPindependent}), and we count the monic irreducible quadratic skew polynomials (Proposition \ref{numquad}). This count governs the random search used to build the codes.
\item We define non linear skew differential Goppa codes (Definition \ref{sdGdef}) and show that the error locator and error evaluator polynomials satisfy a non-commutative key equation (Theorem \ref{thkeyeq}). This leads to a decoding algorithm based on the left extended Euclidean algorithm (Algorithm \ref{Sug}), together with a criterion that detects whether its output is the error locator (Proposition \ref{criterion}). We also give a procedure to recover the error locator in the cases where the decoding algorithm fails (Propositions \ref{addingnewroot} and \ref{findingnewroot} and Algorithm \ref{decodingfailure}).
\item Since the defining equations of these codes have the same shape as in \cite{GLNskewGoppa}, their parity check matrices can be computed in the same way (Proposition \ref{paritycheckmatrix}). We use them to design a Niederreiter-type key encapsulation mechanism based on quadratic skew Goppa codes, including the choice of parameters and the generation of keys (Section \ref{classicalMcEliece}).
\item We estimate the cost of information set decoding against the public code and we propose parameters for the NIST security categories 1, 3 and 5 over \(\field[2^4]\), \(\field[2^6]\) and \(\field[2^8]\) (Section \ref{sec:parameters}). With these parameters, we study experimentally the search of positional polynomials and the frequency of decoding failures (Section \ref{experiments}).
\end{itemize}

The paper is organized as follows. Section \ref{skewpols} collects the necessary background on Ore polynomials, introduces left \(P\)--independence and studies the quadratic case over finite fields. Section \ref{decoding} defines the codes, derives the non-commutative key equation and presents the decoding algorithms and parity check matrices. Section \ref{classicalMcEliece} describes the cryptosystem and the choice of parameters. Section \ref{experiments} reports the experimental results, and Section \ref{conclusions} contains some concluding remarks.

\section{Preliminaries in skew polynomials}\label{skewpols}

In this section, the required algebraic framework is introduced. Most of the results can be found in, or easily derived from, \cite{GLNskewGoppa}.

For a given field \(L\), the ring of Ore polynomials is denoted by \(R = L[x;\sigma,\partial]\), where \(\sigma\) is an automorphism of \(L\) and \(\partial : L \to L\) is a \(\sigma\)-derivation, i.e. it is an additive map satisfying \(\partial(ab) = \sigma(a)\partial(b) + \partial(a) b\) for all \(a,b \in L\). {The additive structure in \(R\) is the usual polynomial sum, whilst the multiplication is determined from the rule 
\[
xa = \sigma(a) x + \partial(a). 
\]
Coefficients in the polynomials are written on the left. The degree (in \(x\)) function is denoted by \(\deg = \deg_x\). A linear polynomial is a degree one polynomial, whilst non linear means degree bigger or equal than two.} In this paper we always assume \(\sigma\) has finite order \(|\sigma| = \mu\). Ore polynomials are fundamental examples of non-commutative rings. They were introduced in \cite{Ore:1933} in their present form, their basic properties may be found in several texts. We mainly follow, and adopt their notation, \cite[Chapter 1, \S 2 and \S 3]{Bueso/Gomez/Verschoren:2003}. In particular, \(R\) is a left and right Euclidean domain. To make the notation precise, the left division algorithm computes, given \(f,d\in R\) with \(d\neq 0\), two Ore polynomials \(q, r \in R\) such that \(f = qd + r\) with \(\deg r < \deg d\). {As a consequence of Euclidean division, \(R\) is a left and right principal ideal domain. So any left and right ideal is generated by one polynomial. Up to multiplying on the left by the inverse of the leading coefficient, we can assume that any left ideal is generated by a monic polynomial. The same phenomena happens on the right side, an easy induction shows that for \(f = \sum_{i=0}^n f_i x^i\) with \(f_n \neq 0\), then \(f \sigma^{-n}(f_n)\) is monic and \(fR = f \sigma^{-n}(f_n)R\). Therefore we can assume that any left or right ideal in \(R\) is generated by a monic polynomial.}

Since \(L\) is a (commutative) field, it follows from \cite[Theorem 1.1.21]{Jacobson:1996} that, from an arithmetic viewpoint, we can assume that \(\sigma\) is the identity or \(\partial = 0\). However, the changes of variable needed to particularize to those assumptions do not respect metrics when Ore polynomials are used to design error correcting codes. 

When \(\partial = 0\), the center of \(R\) is \(Z(R) = K[x^\mu]\), where \(K = L^\sigma\) is the fixed field. 

Although \(R\) is not an \(L\)--algebra, it has a canonical structure of (left) vector space over \(L\). Left ideals inherit this structure and they are vector subspaces. It easily follows that for each \(f \in R\), 
\[
\deg f = \dim_L \left(\frac{R}{Rf}\right).
\]

Given \(f,g \in R\), the notation \(f \mid_r g\) declares that \(f\) is a right divisor of \(g\), which means \(Rg \subseteq Rf\), that is, \(g = uf\) for some \(u \in R\). The notation \(f \mid_\ell g\) is used analogously, meaning \(gR \subseteq fR\). Greatest common left/right divisors and least common left/right multiples are well defined since all left/right ideals are principal. Concretely
\[
Rg + Rf = R \gcrd{g,f}, \quad gR + fR = \gcld{g,f}R
\]
and
\[
Rg \cap Rf = R \lclm{g,f}, \quad gR \cap fR = \lcrm{g,f} R. 
\]
{Since left and right ideals can be generated by monic polynomials, we may assume that greatest common left/right divisors and least common left/right multiples are monic. }

There exist Left and Right Extended Euclidean algorithms (LEEA and REEA, for short) that compute 
greatest common divisors and least common multiples on both sides. It has been well known since \cite[Eq. (24)]{Ore:1933} that 
\begin{equation}\label{degreeformula}
\deg f + \deg g = \deg \lclm{f,g} + \deg \gcrd{f,g}.
\end{equation}

Of course greatest common divisors and least common multiples can be computed for any finite set of polynomials. Although the following lemma is well known, we include it because we have not found a precise reference. 

\begin{lemma}\label{LCM_coprimeness}
Let \(f, h_1, \dots h_m, g_1, \dots, g_m \in R\) such that \(f = h_i g_i\) for each \(1 \leq i \leq m\). Then \(f = \lclm{g_1, \dots, g_m}\) (resp. \(f = \lcrm{h_1, \dots, h_m}\)) if and only if \(\gcld{h_1, \dots, h_m} = 1\) (resp. \(\gcrd{g_1, \dots, g_m} = 1\)).
\end{lemma}

\begin{proof}
Let \(h = \gcld{h_1, \dots, h_m}\), then \(h_i = h h'_i\) for each \(1 \leq i \leq m\) and hence \(f = h h'_i g_i\). Therefore \(\lclm{g_1, \dots, g_m} \mid_r h'_i g_i \mid_r f\). If \(f = \lclm{g_1, \dots, g_m}\) it follows \(h = 1\). Conversely, let \(g = \lclm{g_1, \dots, g_m}\), then \(f = g'g = g'h''_i g_i\) for each \(1 \leq i \leq m\) and suitable \(h''_i \in R\). It follows \(h_i = g' h''_i\), i.e. \(g' \mid_\ell \gcld{h_1, \dots, h_m}\). Consequently \(\gcld{h_1, \dots, h_m} = 1\) implies \(g' = 1\) and \(f = g\). The statement involving least common right multiples and greatest common left divisors follows symmetrically.   
\end{proof}

We recall a very precise statement of the LEEA which provides the Bezout coefficients in each step of the algorithm. This is given in Algorithm \ref{LEEA_alg} and it can be found in \cite[Algorithm 1]{GLNskewGoppa}. 

\begin{algorithm}[!t]
\caption{\texttt{Left Extended Euclidean  Algorithm}}\label{LEEA_alg}
\begin{algorithmic}
\REQUIRE $f, g \in L[x;\sigma,\partial]$ with $f \neq 0, g \neq 0$.
\ENSURE $\{u_i,v_i,r_i\}_{i=0,\ldots ,h, h+1}$ such that $r_i=u_i f + v_i g$ for every $i$, $r_h= \alpha \gcrd{f,g}$ for some \(\alpha \in L \setminus \{0\}\),  and $u_{h+1}f = \lclm{f,g}$.
\STATE $r_0\gets f$, $r_1\gets g$.
\STATE $u_0\gets 1$, $u_1\gets 0$.
\STATE $v_0\gets 0$, $v_1\gets 1$.
\STATE $i\gets 1$.
\WHILE{$r_i\not = 0$}
	\STATE find $q_i, r$ such that \(r_{i-1} = q_i r_i + r\) and $\deg r < \deg r_i$ \COMMENT{Left division algorithm}
	\STATE $r_{i+1}\gets r$
	\STATE $u_{i+1}\gets u_{i-1}-q_iu_i$
	\STATE $v_{i+1}\gets v_{i-1}-q_iv_i$
	\STATE $i\gets i+1$
\ENDWHILE
\RETURN $\{u_i,v_i,r_i\}_{i=0,\ldots ,h, h+1}$
\end{algorithmic}
\end{algorithm}

We recommend the reader a view of \cite[Lemma 1]{GLNskewGoppa} and its proof. 

An Ore polynomial \(0 \neq g \in R\) is said to be invariant if \(Rg = gR\). It is widely known that, in this case, \(f \mid_r g\) if and only if \(f \mid_\ell g\). In particular, if \(p \in R \) is irreducible, \(\gcrd{p,g} = 1\) if and only if \(\gcld{p,g} = 1\). Invariant polynomials have been well studied, in fact, when \(\partial = 0\) they can be factorized as \(g = \alpha \widehat{g} x^m\) where \(\alpha \in L\), \(\widehat{g} \in Z(R)\) and \(m \geq 0\), see \cite[Theorem 1.1.22]{Jacobson:1996}.

\begin{remark}\label{(R/Rg)^*}
If \(g\) is invariant, observe that \(\gcrd{p,g} = 1\) means that \(p + Rg\) is a unit in the ring \(R/Rg\), so there exists a unique \(h \in R\) with \(\deg(h) < \deg(g)\) such that
\(ph - 1 \in Rg\) and \(hp - 1 \in Rg\).
\end{remark}

Recall from \cite[pp.38]{Jacobson:1943} or \cite[pp. 227]{Cohn:1971} that a bound of a polynomial \(f \in R = L[x;\sigma,\partial]\) is a generator of the largest two-sided ideal contained in \(Rf\). Or equivalently a generator of the two-sided ideal \(\operatorname{Ann}_R\left(R / R f\right)\). If we restrict ourselves to monic bounds, then they are unique. Let \(f^*\) be the bound of \(f\). Assume \(\partial = 0\), i.e. \(R = L[x;\sigma]\). By \cite[Lemma 2.11]{GLN_JSC_Ore}, if \(f^* = \widehat{f} x^m\) with \(\widehat{f} \in Z(R)\), there exists \(g\in R\) such that \(f = g x^m\) and \(g^* = \widehat{f}\). Hence the bound of a polynomial \(f\) such that \(\gcrd{f,x} = 1\) is central. 

\begin{remark}\label{invariantarithmetic}
Since intersections and sums of two-sided ideals are again two-sided, it follows that greatest common right/left divisors and least common left/right multiples of invariant polynomials are invariant, and left/right symmetric. Since we are assuming that \(\sigma\) has finite order, by \cite[Theorem 2.2.9]{cohn1995skew} the center \(Z(R)\) of \(R\) is a commutative PID. From this observation it is an easy exercise to prove that greatest common left/right divisors and least common left/right multiples of central polynomials are again central. 
\end{remark}

\subsection{Left \(P\)--independent polynomials.}

Let us introduce a notion similar to \(P\)--independence, in the sense of \cite{Lam/Leroy:1988b, Delenclos/Leroy:2007}, for non linear polynomials. The definition is a direct extension. 

\begin{definition}\label{P-indep}
A set of Ore polynomials \(\{p_1, \dots, p_m\} \subseteq R\) is said to be left \(P\)--independent if 
\(
\textstyle \deg \lclm{p_1, \dots, p_m} = \sum_{i=1}^{m} \deg p_i.
\)
Of course we say that \(p_1, \dots, p_m\) are left \(P\)--independent if the set \(\{p_1, \dots, p_m\}\) is it. 
\end{definition}

\begin{remark}
A subset \(\{\alpha_0, \dots, \alpha_{n-1}\} \subseteq L\) is \(P\)--independent in the sense of \cite{Lam/Leroy:1988b, Delenclos/Leroy:2007} if and only if the set of linear polynomials \(\{x-\alpha_0, \dots, x-\alpha_{n-1}\} \subseteq R\) is left \(P\)--independent in the sense of Definition \ref{P-indep}.
\end{remark}


\begin{remark}
This notion is not left-right symmetric. Let \(R = \field[8][x;\sigma]\) where \(\field[8] = \field[2][\alpha]/\langle \alpha^3 + \alpha + 1 \rangle\) and \(\sigma\) is the Frobenius automorphism, i.e. \(\sigma(a) = a^2\). Let \(f_1 = x^2 + \alpha x + 1\), \(f_2 = x^2 + x + \alpha^2\) and \(f_3 = x^2 + x + \alpha^2 + \alpha\). Then it can be checked that \(f_1, f_2, f_3 \in R\) are irreducible, left \(P\)--independent but 
\(\deg \lcrm{f_1, f_2, f_3} = 4\). 
\end{remark}

\begin{proposition}\label{Pindepequiv}
Let \(R = L[x;\sigma,\partial]\) and \(\{p_1, \dots, p_m\} \subseteq R\). Let \(p = \lclm{p_1, \dots, p_m}\). The following are equivalent.
\begin{enumerate}
\renewcommand{\theenumi}{\roman{enumi}}
\renewcommand{\labelenumi}{(\theenumi)}
\item \(\{p_1, \dots, p_m\}\) is left \(P\)--independent. \label{Pindepequiv1}
\item The canonical monomorphism \(R/Rp \to \bigoplus_{i=1}^m R/Rp_i\) is an isomorphism. \label{Pindepequiv2}
\item There exists an isomorphism \(R/Rp \cong \bigoplus_{i=1}^m R/Rp_i\). \label{Pindepequiv3}
\item For each pair of disjoint subsets \(\{l_1, \dots, l_t\}\) and \(\{k_1, \dots, k_s\}\) of \(\{1, \dots, m\}\), we have \label{Pindepequiv4}
\[
\gcrd{\lclm{p_{l_1}, \dots, p_{l_t}}, \lclm{p_{k_1}, \dots, p_{k_s}}} = 1.
\]
\item \label{Pindepequiv5} For each \(\{l_1, \dots, l_t\} \subseteq \{1, \dots, m\}\), \(\{p_{l_1}, \dots, p_{l_t}\}\) is left \(P\)--independent.
\end{enumerate}
\end{proposition}

\begin{proof}
Observe that 
\[
\deg p = \dim_L \frac{R}{Rp}
\] 
and 
\[
\sum_{i=1}^m \deg p_i = \sum_{i=1}^m \dim_L \frac{R}{Rp_i} = \dim_L \bigoplus_{i=1}^m \frac{R}{Rp_i}.
\]

(\ref{Pindepequiv1}) implies (\ref{Pindepequiv2}). Since 
\[
\deg p = \sum_{i=1}^m \deg p_i
\]
it follows that 
\[
\dim_L \frac{R}{Rp} = \dim_L \bigoplus_{i=1}^m \frac{R}{Rp_i},
\]
therefore the canonical monomorphism is an isomorphism. 

(\ref{Pindepequiv2}) obviously implies (\ref{Pindepequiv3}).

(\ref{Pindepequiv3}) implies (\ref{Pindepequiv1}). We have 
\[
\dim_L \frac{R}{Rp} = \dim_L \bigoplus_{i=1}^m \frac{R}{Rp_i},
\]
therefore 
\[
\deg p = \sum_{i=1}^m \deg p_i
\]
and \(\{p_1, \dots, p_m\}\) is left \(P\)--independent. 

(\ref{Pindepequiv1}) implies (\ref{Pindepequiv5}). Given \(\{l_1, \dots, l_t\} \subseteq \{1, \dots, m\}\), let \(\{k_1, \dots, k_{m-t}\} = \{1, \dots, m\} \setminus \{l_1, \dots, l_t\}\). Then 
\[
\lclm{p_1, \dots, p_m} = \lclm{\lclm{p_{l_1}, \dots, p_{l_t}}, \lclm{p_{k_1}, \dots, p_{k_{m-t}}}}.
\]
Assume \(\{p_{l_1}, \dots, p_{l_t}\}\) is not left \(P\)--independent. Then
\begin{align*}
\deg \lclm{p_1, \dots, p_m} &\leq \deg \lclm{p_{l_1}, \dots, p_{l_t}} + \deg \lclm{p_{k_1}, \dots, p_{k_{m-t}}} \\
&< \sum_{j=1}^t \deg p_{l_j} + \deg \lclm{p_{k_1}, \dots, p_{k_{m-t}}} \\
&\leq \sum_{j=1}^t \deg p_{l_j} + \sum_{j=1}^{m-t} \deg p_{k_j} \\
&= \sum_{i=1}^m \deg p_i,
\end{align*}
where the first and the third inequalities follow from \eqref{degreeformula}, and the second one holds because \(\{p_{l_1}, \dots, p_{l_t}\}\) is not left \(P\)--independent.
Therefore \(\{p_1, \dots, p_m\}\) is not left \(P\)--independent. 

(\ref{Pindepequiv5}) implies (\ref{Pindepequiv4}). Let \(\{l_1, \dots, l_t\}, \{k_1, \dots, k_s\} \subseteq \{1, \dots, m\}\) be a pair of disjoint subsets. Write \(a = \lclm{p_{l_1}, \dots, p_{l_t}}\) and \(b = \lclm{p_{k_1}, \dots, p_{k_s}}\). By \eqref{degreeformula},
\begin{align*}
\deg \gcrd{a,b} &= \deg a + \deg b - \deg \lclm{a,b} \\
&= \sum_{j=1}^t \deg p_{l_j} + \sum_{j=1}^s \deg p_{k_j} - \deg \lclm{p_{l_1}, \dots, p_{l_t}, p_{k_1}, \dots, p_{k_s}} \\
&= 0
\end{align*}
and \(\gcrd{a,b} = 1\).

(\ref{Pindepequiv4}) implies (\ref{Pindepequiv1}). Let us choose the pair \(\{1\}, \{2, \dots, m\} \subseteq \{1, \dots, m\}\). Then 
\[
\deg \gcrd{p_1, \lclm{p_2, \dots, p_m}} = 0.
\]
By \eqref{degreeformula}
\begin{align*}
\deg \lclm{p_1, \dots, p_m} &= \deg \lclm{p_1, \lclm{p_2, \dots, p_m}} \\
&= \deg p_1 + \deg \lclm{p_2, \dots, p_m}.
\end{align*}
An easy iteration of this argument allows to conclude that 
\[
\deg \lclm{p_1, \dots, p_m} = \sum_{i=1}^m \deg p_i, 
\]
i.e. \(\{p_1, \dots, p_m\}\) is left \(P\)--independent. 
\end{proof}

\begin{lemma}
\label{divisorsPindependent}
Let \(\{q_1, \dots, q_m\} \subseteq R\) be left \(P\)--independent and, for each \(1 \leq i \leq m\), let \(p_i \in R\) such that \(p_i \mid_r q_i\). Then \(\{p_1, \dots, p_ m\} \subseteq R\) is left \(P\)--independent.
\end{lemma}

\begin{proof}
Assume that \(\{p_1, \dots, p_m\}\) is not left \(P\)--independent. By (\ref{Pindepequiv4}) in Proposition \ref{Pindepequiv}, there exist disjoint subsets \(\{l_1, \dots, l_t\}\) and \(\{k_1, \dots, k_s\}\) of \(\{1, \dots, m\}\) such that 
\[
h = \gcrd{\lclm{p_{l_1}, \dots, p_{l_t}}, \lclm{p_{k_1}, \dots, p_{k_s}}} \neq 1.
\]
Since \(p_i \mid_r q_i\) for each \(1 \leq i \leq m\), it follows 
\[
h \mid_r \lclm{p_{l_1}, \dots, p_{l_t}} \mid_r \lclm{q_{l_1}, \dots, q_{l_t}}
\]
and 
\[
h \mid_r \lclm{p_{k_1}, \dots, p_{k_s}} \mid_r \lclm{q_{k_1}, \dots, q_{k_s}}.
\]
Then 
\[
1 \neq h \mid_r \gcrd{\lclm{q_{l_1}, \dots, q_{l_t}}, \lclm{q_{k_1}, \dots, q_{k_s}}}.
\]
Using again statement (\ref{Pindepequiv4}) in Proposition \ref{Pindepequiv}, we conclude \(\{q_1, \dots, q_m\}\) is not left \(P\)--independent. 
\end{proof}

\begin{proposition}\label{unionPindependent}
Let \(\{q_1, \dots, q_t\} \subseteq R\) be left \(P\)--independent and, for each \(1 \leq i \leq t\), let \(\{p_{i1}, \dots, p_{im_i}\} \subseteq R\) such that \(p_{ij} \mid_r q_i\) for \(1 \leq j \leq m_i\) and \(1 \leq i \leq t\). Then \(\bigcup_{i=1}^t \{p_{i1}, \dots, p_{im_i}\}\) is left \(P\)--independent if and only if the sets \(\{p_{i1}, \dots, p_{im_i}\}\), for each \(1 \leq i \leq t\), are left \(P\)--independent. 
\end{proposition}

\begin{proof}
By (\ref{Pindepequiv5}) in Proposition \ref{Pindepequiv},  it is enough to prove the implication to the left. So assume the sets \(\{p_{i1}, \dots, p_{im_i}\}\), for each \(1 \leq i \leq t\), are left \(P\)--independent. Let \(p_i = \lclm{p_{i1}, \dots, p_{im_i}}\) for each \(1 \leq i \leq t\). Then 
\(
\deg p_i = \sum_{j=1}^{m_i} \deg p_{ij}
\) 
and \(p_i \mid_r q_i\) for each \(1 \leq i \leq t\). By Lemma \ref{divisorsPindependent}, \(\{p_1, \dots, p_t\}\) is left \(P\)-independent, hence 
\(
\deg \lclm{p_1, \dots, p_t} = \sum_{i=1}^t \deg p_i.
\)
Since 
\begin{equation*}
\lclm{p_{11}, \dots, p_{1m_1}, \dots, p_{t1}, \dots, p_{tm_t}}  = \lclm{\lclm{p_{11}, \dots, p_{1m_1}}, \dots, \lclm{p_{t1}, \dots, p_{tm_t}}} = \lclm{p_1, \dots, p_t},
\end{equation*}
it follows that 
\[
\deg \lclm{p_{11}, \dots, p_{1m_1}, \dots, p_{t1}, \dots, p_{tm_t}} = \sum_{i=1}^t \sum_{j=1}^{m_i} \deg p_{ij},
\]
therefore \(\bigcup_{i=1}^t \{p_{i1}, \dots, p_{im_i}\}\) is left \(P\)--independent.
\end{proof}

The following lemma provides a tool that will be used later. 

\begin{lemma}\label{decompositionlclm}
Let \(\{p_1, \dots, p_m\}\) be left \(P\)--independent such that \(p_1, \dots, p_m\) are irreducible. Let \(f = \lclm{p_1, \dots, p_m}\) and let \(f_1, \dots, f_m \in R\) such that \(f = f_i p_i\) for each \(1 \leq i \leq m\). Then
\(R/f R = \bigoplus_{i=1}^{m} f_i R/f R\).
\end{lemma}

\begin{proof}
Since \(f R \subseteq f_i R\) for all \(1 \leq i \leq m\) and $\gcld{f_1, \ldots, f_m} = 1$ by Lemma \ref{LCM_coprimeness}, we get \(R/fR = \sum_{i=1}^{m} f_i R / f R\). Observe that \(f_i R/f R \cong R/p_iR\), hence it is a simple right \(R\)--module. It follows 
\[
\frac{f_i R}{f R} \cap \sum_{i\neq j=1}^{m} \frac{f_j R}{f R} = \{0\} \text{ or } \frac{f_i R}{f R} \cap \sum_{i\neq j=1}^{m} \frac{f_j R}{f R} = \frac{f_i R}{f R}.
\] 
Assume for a contradiction that the second option is true for some \(i\), then 
\(
f_i R \subseteq \sum_{i\neq j=1}^{m} f_j R
\) 
and
\[
\gcld{f_1, \dots, f_{i-1}, f_{i+1}, \dots, f_m} \mid_\ell f_i.
\]
Consequently \[\gcld{f_1, \dots, f_{i-1}, f_{i+1}, \dots, f_m} = \gcld{f_1, \dots, f_i, \dots, f_m} = 1.\] By Lemma \ref{LCM_coprimeness}, 
\[
\lclm{p_1, \dots, p_m} = f = \lclm{p_1, \dots, p_{i-1}, p_{i+1}, \dots, p_m},
\]
hence \(\{p_1, \dots, p_m\}\) is not left \(P\)--independent. We have proved that 
\[
\frac{f_i R}{f R} \cap \sum_{i\neq j=1}^{m} \frac{f_j R}{f R} = \{0\} \text{ for \(1 \leq i \leq m\)},
\]
therefore \(\sum_{i=1}^{m} f_i R / f R = \bigoplus_{i=1}^{m} f_i R / f R\).
\end{proof}

\subsection{Left \(P\)--independent quadratic irreducible polynomials}

In \cite{GLNskewGoppa}, left \(P\)--independent {linear} polynomials are used to build cryptosystems extending the classical commutative Goppa codes. One goal in this paper is the introduction of a wider family of codes which can be used in a similar fashion. The closest step to the linear case studied in \cite{GLNskewGoppa} is the quadratic case, i.e. \(\deg p_i = 2\) for \(0 \leq i \leq n-1\). Therefore {we consider} a set \(\{p_0, \dots, p_{n-1}\}\) of monic quadratic irreducible left \(P\)--independent skew polynomials. The goal of the subsection is to compute how many of these polynomials we can find in \(L[x;\sigma]\) when \(L\) is a finite field of \(q^m\) elements. 

Hence let \(F = \field[q]\), where \(q = p^d\) for a prime \(p\), \(L = \field[q^m] = \field[p^{dm}]\) and \(\sigma \in \Aut{\field[p^{dm}]}\) defined by \(\sigma(a) = a^{p^s}\) for some \(0 \leq s < dm\). Let \(\delta = \gcd(s,dm)\) and \(\mu = \frac{dm}{\delta}\). Then \(K = L^\sigma = \field[p^\delta]\) and the order of \(\sigma\) is \(\mu\). Let \(R = L[x;\sigma]\). {We know that \(Z(R) = K[x^\mu]\)}. We recall a characterization of irreducibility in our setting. 

\begin{lemma}[{\cite[Corollary 4.6]{GLN_JSC_Ore}}]\label{irreducibility}
Let \(f \in R\) such that \(\gcrd{f,x} = 1\). Then \(f\) is irreducible if and only if its bound \(f^*\) is irreducible in \(Z(R)\) and \(\deg f^* = \mu \deg f\). 
\end{lemma}

\begin{proposition}\label{irreducibledecomposition}
Let \(x^\mu \neq f \in Z(R)\) irreducible in the center. Then there exist irreducible \(f_1, \dots, f_\mu \in R\) such that \(f = \lclm{f_1, \dots, f_\mu}\). 
\end{proposition}

\begin{proof}
Since \(f\) is irreducible over \(Z(R)\) and \(f \neq x^\mu\), the factor ring \(R/Rf\) is simple Artinian, hence the zero ideal is the intersection of \(\eta\) maximal left ideals, i.e.
\[
\frac{Rf}{Rf} = \bigcap_{i=1}^\eta \frac{Rf_i}{Rf}
\]
for \(f_1, \dots, f_\eta\) irreducible divisors of \(f\). Therefore 
\[
Rf = \bigcap_{i=1}^\eta Rf_i
\]
and 
\[
f = \lclm{f_1, \dots, f_\eta}.
\]
Moreover, \(R/Rf\) is isomorphic to the matrix ring \(D^{\eta \times \eta}\) over some division ring \(D\) which is an extension of \(K = \field[p^\delta]\). This extension \(K \subseteq D\) is finite because \(R/Rf\) is finite dimensional over \(K\), so by Wedderburn's Theorem \(D\) is a finite field. By \cite[Lemma 4.2]{GLN_JSC_Ore}, the center of \(R/Rf\) is the field \(Z(R)/Z(R)f\). Then \(D \cong Z(R)/Z(R)f\). Computing dimensions we get
\begin{equation*}
\dim_K \frac{R}{Rf} = \dim_K L \dim_L \frac{R}{Rf} = \mu \deg_x f = \mu (\mu \deg_{x^\mu} f) = \mu^2 \deg_{x^\mu} f
\end{equation*}
and 
\[
\dim_K D^{\eta \times \eta} = \eta^2 \dim_K D = \eta^2 \deg_{x^\mu} f,
\]
So \(\eta = \mu\).
\end{proof}

\begin{remark}\label{decompositionPindependent}
Let \(f,f_1, \dots, f_\mu\in R\) be as in Proposition \ref{irreducibledecomposition}. By Lemma \ref{irreducibility} we have, for each \(1 \leq i \leq \mu\), \(f_i^* = f\) and \(\deg_x f_i = \deg_{x^\mu} f\). Consequently the polynomials \(f_1, \dots, f_\mu\) are left \(P\)--independent. 
\end{remark}

\begin{lemma}\label{centralPindependent}
Let \(c_0, \dots, c_{m-1} \in Z(R)\) monic and irreducible as elements in the center. Then \(c_0, \dots, c_{m-1}\) are left \(P\)--independent if and only if they are different. 
\end{lemma}

\begin{proof}
As observed in Remark \ref{invariantarithmetic}, greatest common right divisors and least common left multiples of central polynomials are again central, therefore they can be computed in \(Z(R)\). Since \(Z(R)\) is a unique factorization domain, the result follows. 
\end{proof}

\begin{theorem}\label{maxPindependent}
Let \(p_0, \dots, p_{n-1} \in R\) be irreducible quadratic left \(P\)--independent polynomials. Then \(n \leq \frac{p^{2\delta} - p^\delta}{2}\mu\). The equality can be reached. 
\end{theorem}

\begin{proof}
By Lemma \ref{irreducibility}, for each \(0 \leq i \leq n-1\), the bound \(p_i^*\) is irreducible over \(Z(R)\) and \(\deg p_i^* = 2 \mu\) or, equivalently, \(\deg_{x^\mu} p_i^* = 2\). Let \(\{q_1, \dots, q_t\} \subseteq Z(R)\) be the set of bounds of \(\{p_0, \dots, p_{n-1}\}\). Since \(Z(R) = \field[p^{\delta}][x^\mu]\), \(t\) is bounded by the number of monic irreducible quadratic polynomials over \(\field[p^\delta]\), i.e. \(t \leq \frac{p^{2\delta}-p^\delta}{2}\). This number can be easily computed, but it is a direct consequence of M\"{o}bius inversion formula, see \cite[Theorem 3.25]{Lidl/Niederreiter:1997}. For each \(1 \leq j \leq t\) let
\[
\{p_{j_1}, \dots, p_{j_{m_j}}\} = \{p_i \in \{p_0, \dots, p_{n-1}\} ~|~ p_i^* = q_j\}.
\]
By (\ref{Pindepequiv5}) in Proposition \ref{Pindepequiv}, \(\{p_{j_1}, \dots, p_{j_{m_j}}\}\) is left \(P\)--independent, therefore by a degree argument \(m_j \leq \mu\). It follows that \(n \leq \frac{p^{2\delta} - p^\delta}{2}\mu\). 

Let \(\{q_1, \dots, q_{(p^{2\delta}-p^\delta)/2}\}\) be the set of all monic quadratic irreducible polynomials in \(Z(R) = K[x^\mu]\). They are left \(P\)--independent by Lemma \ref{centralPindependent}. By Proposition \ref{irreducibledecomposition} and Remark \ref{decompositionPindependent}, for each \(1 \leq j \leq \frac{p^{2\delta} - p^\delta}{2}\) there exist left \(P\)--independent polynomials \(p_{j1}, \dots, p_{j\mu} \in R\) such that \(q_j = \lclm{p_{j1}, \dots, p_{j\mu}}\). Therefore the set 
\[
\left\{p_{11}, \dots, p_{1\mu}, \dots, p_{(p^{2\delta}-p^\delta)/2,1}, \dots, p_{(p^{2\delta}-p^\delta)/2,\mu} \right\}
\]
is left \(P\)--independent by Proposition \ref{unionPindependent}, and it has cardinality \(\frac{p^{2\delta}-p^\delta}{2}\mu\). 
\end{proof}

The oncoming codes and cryptosystems {described} in the next sections need left \(P\)--independent subsets of polynomials. A random search is {will} be used. The knowledge of the number of quadratic irreducible skew polynomials is needed to compute the probability of the success of this search. 

\begin{proposition}\label{numquad}
There are \(\frac{p^\delta(p^{2\delta\mu}-1)}{2(p^{\delta}+1)}\) monic quadratic irreducible skew polynomials in \(R = L[x;\sigma]\). 
\end{proposition}

\begin{proof}
By Lemma \ref{irreducibility}, {restricting to monic polynomials, the irreducible quadratic skew
polynomials are precisely the irreducible factors of irreducible
polynomials of degree \(2\) in} \(Z(R) = K[x^\mu]\). As we claimed in the proof of Theorem \ref{maxPindependent}, there are \(\frac{p^{2\delta}-p^\delta}{2}\) monic irreducible quadratic polynomials in \(Z(R) = K[x^\mu]\). By \cite[Proposition 2.2.2]{CarusoLeBorgne:2017}, each of these polynomials has \([\mu]_{p^{2\delta}} = \frac{p^{2\delta\mu}-1}{p^{2\delta}-1}\) monic irreducible divisors. 
\end{proof}

\section{Codes with non-commutative key equation and their decoding}\label{decoding}

{In this section
we introduce and study skew differential Goppa codes defined with non necessarily linear polynomials.}

\begin{definition}\label{sdGdef}
{Let \(F \subseteq L\) be a field extension and \(R = L[x;\sigma,\partial]\)}. Let \(g \in R\) be a nonzero invariant polynomial {and} \(p_0, \dots, p_{n-1} \in R\) be different polynomials such that \(\deg(p_i) \geq 1\) and  \(\gcrd{p_i, g} = 1\) for all \(0 \leq i \leq n-1\). For each \(0 \leq i \leq n-1\), let \(h_i \in R\) be such that \(\deg(h_i) < \deg(g)\) and 
\begin{equation}\label{eq:rootsinverses}
p_i h_i - 1, h_i p_i - 1 \in R g
\end{equation}
(they exist by Remark \ref{(R/Rg)^*}). Let \(\eta_0, \dots, \eta_{n-1} \in L^*\). We define
\begin{equation}\label{eq:Goppadef}
\mathcal{C}(R,F,g,p_0,\dots,p_{n-1},\eta_0, \dots, \eta_{n-1}) = \left\{ (c_0,\dots, c_{n-1}) \in F^n ~|~ \sum_{i=0}^{n-1} h_i \eta_i c_i = 0 \right\}
\end{equation}
and we call it a \emph{skew differential Goppa code}. We say that \(\{p_0, \dots, p_{n-1}\}\) are the positional polynomials, \(g\) is the (skew differential) Goppa polynomial and \(h_0, \dots, h_{n-1}\) are the parity check polynomials. {The code \(\mathcal{C}\) is said linear, non linear or quadratic if all positional polynomials are linear, non linear or quadratic respectively. Linear skew differential Goppa codes when \(p_i\) is monic linear for each \(0 \leq i \leq n-1\), are called skew differential Goppa codes in \cite{GLNskewGoppa}.} {We are specially interested in the \(\partial = 0\) case.} 
\end{definition}

{By a degree argument, equation \eqref{eq:Goppadef} is equivalent to}
\begin{equation}\label{eq:Goppadef2}
\sum_{i=0}^{n-1} h_i \eta_i c_i \in R g.
\end{equation}

For the rest of this section a code \(\mathcal{C} = \mathcal{C}(R,F,g,p_0,\dots,p_{n-1},\eta_0, \dots, \eta_{n-1})\) is fixed. We denote by \(\{\varepsilon_i ~|~ 0 \leq i \leq n-1\}\) the canonical basis of \(F^n\). 

Let 
\[
\zeta_\nu = \max\{ \deg \lclm{p_{i_1}, \dots, p_{i_\nu}} ~|~ 0 \leq i_1 < \dots < i_\nu \leq n-1\},
\]
i.e. \(\zeta_\nu\) is the largest degree of polynomials which can be obtained as least common left multiples of \(\nu\) elements in \(\{p_0, \dots, p_{n-1}\}\).

Let \(c \in \mathcal{C}\) and \(r \in F^n\) such that
\[
r = c + e
\]
for some \(e = \sum_{j=1}^\nu e_{j} \varepsilon_{k_j}\) with \(e_j \neq 0\) for \(1 \leq j \leq \nu\). The \emph{syndrome polynomial} is defined and computed as 
\[
s = \sum_{i=0}^{n-1} h_i \eta_i r_i. 
\]
By \eqref{eq:Goppadef2}, it follows that 
\begin{equation}\label{eq:syndromeanderrors}
s - \sum_{j=1}^\nu h_{k_j} \eta_{k_j} e_j = \sum_{i=0}^{n-1} h_i \eta_i c_i \in Rg = gR.
\end{equation}
So the syndrome polynomial depends on \(e\), so we can say that \(s\) is the syndrome polynomial associated to \(e\). 

The \emph{error locator polynomial} associated to \(e\) is defined as 
\[
\lambda = \lclm{\{p_{k_j}~|~1 \leq j \leq \nu\}} \in R.
\]

It follows \(\deg(\lambda) \leq \zeta_\nu\) and, for each \(1 \leq j \leq \nu\), there exists \(\rho_{k_j} \in R\) such that \(\deg(\rho_{k_j}) + \deg(p_{k_j}) =  \deg(\lambda)\) and 
\begin{equation}\label{eq:rho's}
\lambda = \rho_{k_j} p_{k_j}.
\end{equation}
The \emph{error evaluator polynomial} associated to \(e\) is defined as 
\[
\omega = \sum_{j=1}^\nu \rho_{k_j} \eta_{k_j} e_j.
\]
Therefore \(\deg(\omega) < \deg(\lambda) \leq \zeta_\nu\). 

Our next aim is to derive and solve a non-commutative key equation that relates syndrome, locator and evaluator polynomials. We recall a result from \cite{GLNskewGoppa} which {will} be required.

\begin{lemma}[{\cite[Lemma 2]{GLNskewGoppa}}]\label{keyeqsolver}
Let \(f,g \in R\) such that \(\deg f < \deg g = \chi\). Assume that there exist \(\kappa, \lambda, \omega \in R\) such that \(\kappa g + \lambda f = \omega\), \(\deg \lambda \leq \left\lfloor \frac{\chi}{2} \right\rfloor\) and \(\deg \omega < \left\lfloor \frac{\chi}{2} \right\rfloor\).
Let $u_I,v_I$ and $r_I$ be the (partial) Bezout coefficients returned by the LEEA with input $g$ and $f$, where $I$ is the index determined by the conditions $\deg r_{I-1} \geq \left\lfloor \frac{\chi}{2} \right\rfloor$ and $\deg r_I < \left\lfloor \frac{\chi}{2} \right\rfloor$. Then there exists \(h \in R\) such that \(\kappa = h u_I\), $\lambda = h v_I$ and $\omega = h r_I$.
\end{lemma}

Next result extends \cite[Theorem 1]{GLNskewGoppa}.

\begin{theorem}\label{thkeyeq}
The error locator \(\lambda\) and the error evaluator \(\omega\) polynomials satisfy the non-commutative key equation
\begin{equation}\label{keyeqmod}
\omega = \kappa g + \lambda s, 
\end{equation}
for some \(\kappa \in R\). 
Assume that \(\zeta_\nu \leq \left \lfloor \frac{\chi}{2} \right\rfloor\) where \(\chi = \deg g\). Let $u_I,v_I$ and $r_I$ be the Bezout coefficients returned by the left extended Euclidean algorithm with input $g$ and $s$, where $I$ is the index determined by the conditions $\deg r_{I-1}\geq \left\lfloor \frac{\chi}{2} \right\rfloor$ and $\deg r_I < \left\lfloor \frac{\chi}{2} \right\rfloor$. Then there exists \(h \in R\) such that \(\kappa = h u_I\), $\lambda = h v_I$ and $\omega = h r_I$.
\end{theorem}

{The proof is a straightforward adaptation of that of} \cite[Theorem 3]{GLNskewGoppa}. We include it for self-completeness. 

\begin{proof}
Since $p_i h_i  + R g  = 1 + Rg$ for all \(0 \leq i \leq n-1\), we get from \eqref{eq:syndromeanderrors} the following computation in the ring $R/Rg$: 
\begin{equation*}
\begin{split}
\lambda s + Rg &=  \sum_{j=1}^\nu \lambda h_{k_j} \eta_{k_j} e_j + R g \\
&= \sum_{j=1}^\nu \rho_{k_j} p_{k_j} h_{k_j} \eta_{k_j} e_j + R g \\
&= \sum_{j=1}^\nu \rho_{k_j} \eta_{k_j} e_j + R g \\
&= \omega + R g.
\end{split}
\end{equation*}
This proves \eqref{keyeqmod}. By construction, 
\[
\deg s \leq \max\left\{ \deg(h_i) | 0 \leq i \leq n-1 \right\} < \deg g, 
\]
so the second statement of the theorem follows from Lemma \ref{keyeqsolver}.
\end{proof}

From now on we assume 
\[\zeta_\nu \leq \left\lfloor \frac{\deg g}{2} \right\rfloor.\] 
In \cite[\S 3]{GLNskewGoppa} it is discussed whether the output of the LEEA actually computes the locator and evaluator polynomials. It follows from Theorem \ref{thkeyeq} that the condition \(\gcld{\lambda,\omega} = 1\) implies that \(\lambda\) and \(\omega\) are left associated to \(v_I\) and \(r_I\), respectively. In our current non-commutative setting the condition \(\gcld{\lambda,\omega} = 1\) is not always satisfied (see \cite[Example 3]{GLNskewGoppa}). 

Even if LEEA outputs the locator and evaluator polynomials we need to be sure that we can recover the error positions from \(\lambda\). Statement (\ref{Pindepequiv5}) in Proposition \ref{Pindepequiv} is the key to deduce error positions from the locator polynomial, in a similar way to \cite[Proposition 1]{GLNskewGoppa} when the positional polynomials are left \(P\)--independent. 

\begin{proposition}\label{rootslocator}
Let \(\{p_0, \dots, p_{n-1}\}\) be left \(P\)--independent and \(\lambda = \lclm{\{p_{k_j}~|~1 \leq j \leq \nu\}}\). Then \(p_k \mid_r \lambda\) if and only if \(k \in \{k_1, \dots, k_\nu\}\).
\end{proposition}

\begin{proof}
It is obvious that \(k \in \{k_1, \dots, k_\nu\}\) implies \(p_k \mid_r \lambda\). If \(p_k \mid_r \lambda\) with \(k \notin \{k_1, \dots, k_\nu\}\) then \(\{p_k, p_{k_1}, \dots, p_{k_\nu}\}\) is not left \(P\)--independent, which is a contradiction. 
\end{proof}

\subsection{Decoding algorithm with unlikely decoding failure}
We will give in Proposition \ref{criterion} a criterion on the partial outputs of LEEA to decide  if  \(\lambda \) is left associated to \(v_I\). This leads to a decoding algorithm  (Algorithm \ref{Sug}) that turns out to work in most cases. Later, we will discuss how to correctly decode in the rare cases when decoding failure happens in the output of Algorithm \ref{Sug}. Our approach is adapted from \cite[Lemma 26 and Theorem 15]{gln2017sugiyama} and \cite[Proposition 2]{GLNskewGoppa}.

\begin{proposition}\label{criterion}
Assume \(p_0, \dots, p_{n-1}\) are left \(P\)--independent and irreducible. Let $u, v, r \in R$ such that $u g + v s = r$, $h u = \kappa$, $h v = \lambda$ and $h r = \omega$ for some $h \in R$. Let $T=\{s_1, s_2, \dots,s_m\} = \{ 0 \leq i \leq n-1 ~|~ p_i \mid_r v\}$. Then \(\deg v = \sum_{i=1}^m \deg p_{s_i}\) if and only if $\deg h = 0$.
\end{proposition}

\begin{proof}
Since \(v \mid_r \lambda\), every {(irreducible) right divisor} of \(v\) is a right {divisor} of \(\lambda\), hence \(\{s_1, \dots, s_m\} \subseteq \{k_1, \dots, k_\nu\}\) by Proposition \ref{rootslocator}. We reorder the set of error positions in such a way that $T=\{k_1, \ldots ,k_m\}$ with $m \leq \nu$. If $\deg h = 0$, then $m = \nu$ and $\deg v = \deg \lambda = \sum_{j = 1}^\nu \deg p_{k_j}$ since \(\{p_{k_1}, \dots, p_{k_\nu}\}\) is left \(P\)--independent by Proposition \ref{Pindepequiv}. Conversely, if $\deg v = \sum_{j=1}^m \deg p_{k_j}$, then 
\[
v = \lclm{\{p_{k_j} ~|~1 \leq j \leq m\}}
\]
by left \(P\)--independence up to a scalar. Recall that \(\lambda = \rho_{k_j} p_{k_j}\) and write $v = \rho'_{k_j} p_{k_j}$ for all $1 \leq j \leq m$. Since 
\[
\deg r = \deg \omega - \deg h = \deg \omega + \deg v - \deg \lambda < \deg v,
\] 
we get from Lemma \ref{decompositionlclm} that 
\[
\frac{R}{v R} = \bigoplus_{j=1}^m \frac{\rho'_{k_j} R}{v R},
\]
hence $r = \sum_{j=1}^m \rho'_{k_j} a_{k_j}$ for some $a_{k_1},\ldots, a_{k_m} \in R$ such that \(\deg a_{k_j} < \deg v - \deg \rho'_{k_j}\). On the other hand, $\lambda = h v$. Thus, for any $1 \leq j \leq m$, $\rho_{k_j} p_{k_j} = h \rho'_{k_j} p_{k_j}$, so $\rho_{k_j} = h \rho'_{k_j}$. Now, $h r = \omega$, so 
\begin{equation}\label{aux}
\sum_{j=1}^m \rho_{k_j} a_{k_j} = h \left( \sum_{j=1}^m \rho'_{k_j} a_{k_j} \right) = h r = \omega = \sum_{j=1}^m \rho_{k_j} \eta_{k_j} e_j + \sum_{j=m+1}^\nu \rho_{k_j} \eta_{k_j} e_{j}.
\end{equation}
Again by Lemma \ref{decompositionlclm}, 
\[
\frac{R}{\lambda R} = \bigoplus_{j=1}^\nu \frac{\rho_{k_j} R}{\lambda R},
\]
and for each \(1 \leq j \leq m\), \(\deg \rho_{k_j} + \deg a_{k_j} = \deg h + \deg \rho'_{k_j} + \deg a_{k_j} < \deg h + \deg v = \deg \lambda\). Therefore, since $0 \neq \eta_{k_j} e_j \in L$ for every $1 \leq j \leq \nu$, equation \eqref{aux} implies that $m = \nu$ and, thus, $\deg h = 0$.
\end{proof}

Theorem \ref{thkeyeq} and Proposition \ref{criterion} support the consistency of a decoding algorithm which is presented as Algorithm \ref{Sug}.

\begin{algorithm}[!t]
\caption{Decoding algorithm for skew differential Goppa codes with unlikely decoding failure}\label{Sug}
\begin{algorithmic}[5]
\REQUIRE A non linear skew differential Goppa code \(\mathcal{C} = \mathcal{C}(R,F,g,p_0,\dots,p_{n-1},\eta_0,\dots,\eta_{n-1})\) of length \(n\), correction capability \(t\), positional polynomials \(\{p_0, \dots, p_{n-1}\} \subseteq R\) left \(P\)--independent and irreducible, \(\eta_0, \dots, \eta_{n-1} \in L^*\), invariant polynomial \(g \in L[x;\sigma,\partial]\) with \(\deg(g) = 2\zeta_t\), and parity check polynomials \(h_0, \dots, h_{n-1} \in L[x;\sigma,\partial]\) of degree less or equal than \(2\zeta_t-1\).
\REQUIRE A received polynomial $y=\sum_{i=0}^{n-1}y_ix^i$.
\ENSURE A vector \(e \in F^n\) such that \(\weight(e) \leq t\) and \(y-e \in \mathcal{C}\), or \emph{decoding failure}.
\STATE \(s \gets \sum_{i=0}^{n-1} h_i \eta_i y_i\)
\IF{$s=0$}
	\RETURN $0$
\ENDIF
\STATE \COMMENT{LEEA}
\STATE \(r_{prev} \gets g\), \(r_{curr} \gets s\), \(v_{prev} \gets 0\), \(v_{curr} \gets 1\)
\WHILE{\(\deg(r_{curr}) \geq \zeta_t\)}
	\STATE \(f,r \gets \operatorname{l-quo-rem}(r_{prev},r_{curr})\)
	\STATE \(v \gets v_{prev} - f v_{curr}\), \(v_{prev} \gets v_{curr}\), \(r_{prev} \gets r_{curr}\), \(v_{curr} \gets v\), \(r_{curr} \gets r\)
\ENDWHILE
\STATE \COMMENT{Finding error positions}
\STATE $pos \gets \{\}$, \(other = \{0, \dots, n-1\}\)
\FOR{\(0 \leq i \leq n-1\)}
	\IF{$p_i \mid_r v_{curr}$}
		\STATE $pos \gets pos \cup \{i\}$, \(other = other \setminus \{i\}\)
	\ENDIF
\ENDFOR
\IF{$\deg(v_{curr}) > \sum_{j \in pos} \deg(p_j)$}
	\STATE `Decoding failure'
	\STATE \textbf{stop}
\ENDIF
\STATE \COMMENT{Finding error values}
\FOR{\(j \in pos\)}
	\STATE $\rho_j\gets \operatorname{l-quo}(v_{curr},p_j)$
\ENDFOR
\STATE Solve the linear system $r_{curr}=\sum_{j\in pos}\rho_j \eta_j e_j$ \label{Sug:LS}
\STATE $e \gets \sum_{j\in pos} e_jx^j$
\RETURN $e$
\end{algorithmic}
\end{algorithm}

\subsection{Solving decoding failures}

Proposition \ref{criterion} gives a sufficient condition which tells us if we have actually found the solution of \eqref{keyeqmod}, and, therefore, the output of Algorithm \ref{Sug} is the error polynomial. Otherwise, we have not found the locator, so we need to find new right divisors of \(\lambda\). We are still assuming that \(p_0, \dots, p_{n-1}\) are left \(P\)--independent and irreducible. 

\begin{proposition}\label{addingnewroot}
Let $u, v, r \in R$ such that $u g + v s = r$, $h u = \kappa$, $h v = \lambda$ and $h r = \omega$ for some $h \in R$. Let \(k \in \{0, \dots, n-1\}\) such that \(p_k \nmid_r v\) but \(p_k \mid_r \lambda\).  Set  \(v' = \lclm{p_k,v}\) and let \(h'' \in R\) such that \(h'' v = v'\). Define  \(u' = h'' u\) and \(r' = h'' r\). Then $u' g + v' s = r'$, $h' u' = \kappa$, $h' v' = \lambda$ and $h' r' = \omega$ for some $h' \in R$.
\end{proposition}

\begin{proof}
This proof follows step by step the one in \cite[Proposition 3]{GLNskewGoppa} replacing linear polynomials by general ones. 
\end{proof}

\begin{proposition}\label{findingnewroot}
Assume \(\lambda = h v\) with \(\deg h \geq 1\). Let \(\{s_1, \dots, s_m\} = \{ i \in \{0, \dots, n-1\} ~|~ p_i \mid_r v\}\) and \(\{l_1, \dots, l_r\} = \{0, \dots, n-1\} \setminus \{s_1, \dots, s_m\}\). Assume \(\deg v > \sum_{j=1}^m \deg p_{s_j}\). For any $1 \leq i \leq r$, let $f_i = \lclm{f_{i-1},p_{l_i}}$ with $f_{0} = v$. Then:
\begin{enumerate}
\item There exists \(d \geq 1\) such that $\deg(f_{d-1})=\deg(f_d)$,
\item If \(d_0\) is the minimal index such that $\deg(f_{d_0-1})=\deg(f_{d_0})$, then \(l_{d_0} \in \{k_1, \dots, k_\nu\}\).
\end{enumerate}
\end{proposition}

The proof is quite similar to \cite[Proposition 4]{GLNskewGoppa}, with some technical differences concerning degrees. We include it for convenience of the reader. 

\begin{proof}
For any $1\leq i\leq r$, let $\lambda_i=\lclm{\lambda_{i-1},p_{l_i}}$ with $\lambda_{0} = \lambda$. It is clear that $f_i \mid_r \lambda_i$ for {all} $1 \leq i \leq r$. Observe that \(\{s_1, \dots, s_m\} \subseteq \{k_1, \dots, k_\nu\}\) by Proposition \ref{rootslocator}, and in consequence \(\lambda_r = \lclm{p_0, \dots, p_{n-1}}\). Assume \(\deg f_i < \deg f_{i-1} + \deg p_{l_i}\). Then, using \eqref{degreeformula},
\begin{equation*}
\deg f_{i-1} + \deg p_{l_i} > \deg f_i = \deg \lclm{f_{i-1},p_{l_i}} = \deg f_{i-1} + \deg p_{l_i} - \deg \gcrd{f_{i-1},p_{l_i}}.
\end{equation*}
It follows that \(\deg \gcrd{f_{i-1},p_{l_i}} \geq 1\). Since \(p_{l_i}\) is irreducible, we have \(\deg \gcrd{f_{i-1},p_{l_i}} = \deg p_{l_i}\), so \(\deg f_i = \deg f_{i-1}\). Consequently, \(\deg f_i = \deg f_{i-1}\) or \(\deg f_i = \deg f_{i-1} + \deg p_{l_i}\). Suppose that the sequence $\{\deg(f_i)\}_{0\leq i\leq r}$ is strictly increasing. Hence $\deg(f_{r}) = \deg(v) + \sum_{i=1}^r \deg(p_{l_i}) > \sum_{j=1}^m \deg(p_{s_j}) + \sum_{i=1}^r \deg(p_{l_i})$ because, by hypothesis, \(\deg(v) > \sum_{j=1}^m \deg(p_{s_j})\). {This is not possible since $f_{r} \mid_r \lambda_{r} = \lclm{\{p_i ~|~ 0 \leq i \leq n-1\}}$, whose degree is \(\sum_{i=0}^{n-1} \deg(p_i)\) by left \(P\)--independence.} So there exists a minimal $d_0 \geq 1$ such that $\deg(f_{d_0-1}) = \deg(f_{d_0})$. Now, 
\[
p_{l_{d_0}} \mid_r f_{d_0-1} \mid_r \lambda_{d_0-1} = \lclm{\lambda, p_{l_1}, \ldots, p_{l_{d_0-1}}}.
\]
Since $l_{d_0} \neq l_1, \ldots, l_{d_0-1}$, we get $p_{l_{d_0}} \mid_r \lambda$. Thus, $l_{d_0} \in \{k_1, \dots, k_\nu\}$ by Proposition \ref{rootslocator}.
\end{proof}

In the same way that \cite[Propositions 3 and 4]{GLNskewGoppa}, Propositions \ref{addingnewroot} and \ref{findingnewroot} provide a way to find the locator if a decoding failure happens. This is presented in Algorithm \ref{decodingfailure}. 

\begin{algorithm}[!t]
\caption{Solving decoding failures}\label{decodingfailure}
\begin{algorithmic}[5]
\REQUIRE A skew differential Goppa code \(\mathcal{C} = \mathcal{C}(R,F,g,p_0,\dots,p_{n-1},\eta_0,\dots,\eta_{n-1})\) of length \(n\), correction capability \(t\), positional polynomials \(\{p_0, \dots, p_{n-1}\} \subseteq R\) left \(P\)--independent and irreducible, \(\eta_0, \dots, \eta_{n-1} \in L^*\), invariant polynomial \(g \in L[x;\sigma,\partial]\) with \(\deg(g) = 2\zeta_t\), and parity check polynomials \(h_0, \dots, h_{n-1} \in L[x;\sigma,\partial]\) of degree less or equal than \(2\zeta_t-1\).
\REQUIRE The polynomials \(v_{curr}, r_{curr}\) and the sets \(pos, other\) in Algorithm \ref{Sug}
\ENSURE The locator and evaluator polynomials \(\lambda, \omega\).
\WHILE{$\deg(v_{curr}) > \sum_{i \in pos} \deg(p_i)$}\label{decfailure}
	\STATE \(f \gets v_{curr}\), \(e \gets \deg(f)\)
	\STATE \(i \gets \text{one element in } other\), \(other = other \setminus \{i\}\)
	\STATE \(f \gets \lclm{f, p_i}\)
	\WHILE{\(\deg(f) > e\)}
		\STATE \(e \gets e + \deg(p_i)\)
		\STATE \(i \gets \text{one element in } other\), \(other = other \setminus \{i\}\)
		\STATE $f\gets \lclm{f, p_i}$
	\ENDWHILE
	\STATE \(pos = pos \cup \{i\}\), \(other = \{0, \dots,n-1\} \setminus pos\)
	\STATE \(v \gets v_{curr}\), \(v_{curr} \gets \lclm{v, p_i}\), \(h \gets \operatorname{l-quo}(v_{curr},v)\), \(r_{curr} \gets h r_{curr}\)
	\FOR{\(i \in other\)}
		\IF{$p_i \mid_r v_{curr}$}
			\STATE $pos \gets pos \cup \{i\}$, \(other = other \setminus \{i\}\)
		\ENDIF
	\ENDFOR
\ENDWHILE
\RETURN $v_{curr}$, $r_{curr}$
\end{algorithmic}
\end{algorithm}

\subsection{Parity check matrices}

The parallelism between the codes we are developing here and those in \cite{GLNskewGoppa} is quite evident. The replacement of linear polynomials by irreducible polynomials of any degree still allows a fast enough decoding algorithm. What we have to pay to follow this path is the degree of the invariant polynomial, which increases with respect to the one corresponding to linear positional ones. {Recall that a skew differential Goppa code \(\mathcal{C}\) is defined in equation \eqref{eq:Goppadef}, i.e.
\[
(c_0,\dots, c_{n-1}) \in \mathcal{C} \iff \sum_{i=0}^{n-1} h_i \eta_i c_i = 0.
\]
This equation is the same that \cite[eq. (2)]{GLNskewGoppa}, therefore a parity check matrix for \(\mathcal{C}\) can be obtained in the same way that \cite[\S 4]{GLNskewGoppa}.
}
Concretely let \(\partial = 0\), i.e. \(R = L[x;\sigma]\), where \(L\) is a degree \(m\) extension of a given field \(F\), and \(\sigma\) is a field automorphism of \(L\) of finite order \(\mu\).

Let \(\mathcal{C} = \mathcal{C}(R,F,g,p_0,\dots,p_{n-1},\eta_0, \dots, \eta_{n-1})\) and let \(h_0, \dots, h_{n-1}\) be the parity check polynomials. Let \(\deg(g) = \chi\), then \(h_i = \sum_{j=0}^{\chi-1} h_{i,j} x^j\). Let us define  
\[
\widehat{H} = \Big( \sigma^{-j}(h_{i,j}) \eta_i \Big)_{\genfrac{}{}{0pt}{3}{0 \leq j \leq \chi-1}{0 \leq i \leq n-1}} \in L^{\chi \times n},
\]
i.e. the entry of \(\widehat{H}\) in row \(j\) and column \(i\) is \(\sigma^{-j}(h_{i,j}) \eta_i\), where rows and columns are numbered from \(0\).

From \(\widehat{H}\) we can derive a parity check matrix for \(\mathcal{C}\) as in \cite{GLNskewGoppa}. We include the statement of this result for self-completeness. 

\begin{proposition}[{\cite[Proposition 7]{GLNskewGoppa}}]\label{paritycheckmatrix}
For each \(\alpha \in L\), let \(\tovector(\alpha)\) denote its \(F\)--coordinates, as a column vector, with respect to a fixed \(F\)--basis of \(L\). Let
\[
H = \Big(\begin{matrix} \tovector(\sigma^{-j}(h_{i,j}) \eta_i) \end{matrix}\Big)_{\genfrac{}{}{0pt}{3}{0 \leq j \leq \chi-1}{0 \leq i \leq n-1}} \in \matrixspace{(\chi m) \times n}{F}.
\]
Then \(H\) is a parity check matrix for \(\mathcal{C}\). 
\end{proposition}

\section{A McEliece cryptosystem based on quadratic skew Goppa codes}\label{classicalMcEliece}

To design a quadratic skew Goppa code \(\mathcal{C}\) we choose as alphabet a finite field \(F = \field[q]\) where \(q = p^d\) for a prime \(p\). Next, we set the length \(n\) and the correction capacity \(t < n/2\). In general, this parameter \(t\) will be much smaller than \(n\).

{
Since the positional polynomials \(p_0, \dots, p_{n-1}\) are chosen to be monic, irreducible, and quadratic, the maximum degree of the error locator polynomial is \(\zeta_t = 2t\).
}
Algorithms \ref{Sug} and \ref{decodingfailure} guarantee that we may successfully decode if we set the invariant skew Goppa polynomial \(g\) such that
\begin{equation}\label{tdeg_quad}
\zeta_t \leq \left\lfloor \frac{\deg g}{2} \right\rfloor \text{ i.e. } 2t \leq \left\lfloor \frac{\deg g}{2} \right\rfloor.
\end{equation}
Therefore, we set \(\deg g = 4t\).

We must build the skew polynomial ring \(R = L[x;\sigma]\), where \(L\) is an extension of \(F\) of degree \(m\), so \(L = \field[q^m]\). The parity check matrix over \(F\) obtained from Proposition \ref{paritycheckmatrix} has size \(\deg(g) \times m \times n = 4tm \times n\). We choose \(t, n, m\) such that \(4tm \leq n\). If \(4tm\) is too close or too far from \(n\), we get codes with very small or very large dimension. 

From the relation
\begin{equation}\label{dimrank_quad}
\dim_F \mathcal{C} = n - \operatorname{rank} (H) \geq n - 4tm,
\end{equation}
we obtain that, by choosing 
\[
m \leq \frac{n}{8t},
\]
we achieve a code rate bounded by
\[
\frac{\dim_F \mathcal{C}}{n} \geq 0.5. 
\]

Should the dimension of \(\mathcal{C}\) be larger than the expected minimal value \(n - 4tm\), we randomly choose a linear subcode \(\mathcal{C'}\) of \(\mathcal{C}\) with that dimension. By setting 
\[
\frac{n}{20t} \leq m \leq \frac{n}{8t},
\]
we ensure code rates in well-studied cryptanalytic ranges, e.g. \(0.5 \leq \frac{\dim_F \mathcal{C}'}{n} \leq 0.8\).

The field automorphism \(\sigma\) of \(L\) is given as a power of the Frobenius automorphism \(\tau\), i.e. \(\tau(a) = a^p\). We pick \(1 \leq s < dm\) and set \(\delta = \gcd(s, dm)\). Define \(\sigma = \tau^s\), which has order
\[
\mu = \frac{dm}{\delta},
\]
and \(K = L^\sigma = \field[p^\delta]\). The choice \(s = 0\), that is, \(\sigma = \mathrm{id}\), gives a commutative polynomial ring and it is excluded from our construction. 

The construction of the skew Goppa code \(\mathcal{C}\) requires the specification of a left \(P\)--independent set of \(n\) monic quadratic irreducible skew polynomials, and an invariant polynomial \(g \in R\) satisfying \(\gcrd{p_i, g} = 1\) for all \(0 \leq i \leq n-1\). By Theorem \ref{maxPindependent}, the maximum number of left \(P\)-independent irreducible quadratic polynomials in \(R\) is \(\frac{p^{2\delta} - p^\delta}{2}\mu\). Thus, we require the length \(n\) to satisfy the inequality
\begin{equation}\label{nboundedbymdelta_quad}
n \leq \frac{p^{2\delta} - p^\delta}{2} \mu = \frac{dm(p^{2\delta}-p^\delta)}{2\delta}. 
\end{equation}

So, given \(n, t, q=p^d\), we want to find \(m, \delta\) such that 
\begin{equation}\label{mdeltarestrictions_quad}
\max \left\{ \frac{n}{20t}, \frac{2n \delta}{d(p^{2\delta} - p^\delta)} \right\} \leq m \leq \frac{n}{8t}, \quad \delta \mid dm \text{ and } \delta < dm.
\end{equation}

Our proposal of a McEliece cryptosystem follows the version of Niederreiter \cite{Niederreiter:1986}, by means of a Key Encapsulation Mechanism. 

\subsection{Key schedule}

The input is \(n \gg t\) and \(F = \field[q]\) with \(q= p^d\). 

\subsubsection{Construction of additional parameters}\label{additionalparameters} 
In order to generate the public and private keys for the cryptosystem, the parameters \(m, s\) satisfying the previous constraints have to be found. In order to find a pair \(m, s\) we proceed as follows. First we compute all  possible pairs \(m,\delta\) satisfying \eqref{mdeltarestrictions_quad} and we randomly choose one of those pairs. Next, we pick a random \(1 \leq s < dm\) such that \(\delta = \gcd(s, dm)\). We set \(k = n - 4t\left\lfloor \frac{n}{8t} \right\rfloor\), the smallest possible dimension according to \eqref{mdeltarestrictions_quad}, \(\mu = \frac{dm}{\delta}\), \(L = \field[q^m]\), \(K = \field[p^\delta]\), and \(\sigma = \tau^s : L \to L\). Fix a basis of \(L\) over \(F\) and denote \(\tovector : L \to F^m\) the map providing the coordinates with respect to this basis. Let \(R = L[x;\sigma]\). 

\subsubsection{Left \(P\)-independent set of quadratic polynomials}\label{LeftPindependentset} 
Unlike the case of linear evaluation points (where elements from \(L^*\) are selected), here we need to find \(n\) monic, irreducible, and left \(P\)-independent quadratic polynomials. 

By Proposition \ref{numquad}, there are exactly
\[
N = \frac{p^\delta(p^{2\delta\mu}-1)}{2(p^\delta+1)}
\]
monic quadratic irreducible skew polynomials in \(R\). Because \(N\) is generally much larger than the required length \(n\) and the left \(P\)-independence is effectively governed by their bounds being distinct (supported by Theorem \ref{maxPindependent} and Lemma \ref{centralPindependent}), a random search easily yields the positional polynomials. 

We perform a random search: generate a random monic quadratic polynomial in \(R\) with nonzero constant term, check its irreducibility via Lemma \ref{irreducibility}, and verify that the proposed polynomial is left \(P\)-independent from the already chosen ones. Concretely, once we have computed left \(P\)--independent quadratic irreducible \(p_0, \dots, p_{i-1} \in R\), i.e. \(\deg(\lclm{p_0, \dots, p_{i-1}}) = 2i\), we pick a random new candidate \(p_i \in R\) quadratic irreducible and add to the list if \(\deg(\lclm{p_0, \dots, p_{i-1}, p_i}) = 2(i+1)\).
We store them as \(\mathsf{E} = \{p_0, \dots, p_{n-1}\}\) once we successfully gather \(n\) elements.

\begin{remark}
In order to build the code it is also necessary to choose \(\eta_0, \dots, \eta_{n-1} \in L^*\). These elements would provide an additional layer of security since they mask the actual values of errors. In our implementations we usually pick \(\eta_0 = \dots = \eta_{n-1} = 1\). 
\end{remark}

\subsubsection{Skew Goppa polynomial and parity check polynomials}\label{pointsandpolynomials} 
For the skew Goppa polynomial, we randomly choose a monic irreducible polynomial \(h(y) \in K[y]\) such that \(\deg_y(h) = \left\lfloor 4t / \mu \right\rfloor\) and set \(g = h(x^\mu) x^{4t \bmod \mu}\), which gives exactly \(\deg g = 4t\). We have to be sure that \(\gcrd{p_i, g} = 1\) for each \(0 \leq i \leq n-1\). If \(\left\lfloor \frac{4t}{\mu} \right\rfloor \neq 2\), this is automatically guaranteed. If \(\left\lfloor \frac{4t}{\mu} \right\rfloor = 2\) we have to check that \(h(x^\mu)\) is not the bound of any \(p_i\). 
 
Finally, the REEA allows to compute \(h_0, \dots, h_{n-1} \in R\) such that, for each \(0 \leq i \leq n-1\), \(\deg(h_i) < 4t\) and 
\[
p_i h_i - 1 \in Rg.
\]
By a degree argument, \(4t-2 \leq \deg(h_i) \leq 4t - 1\). 

\subsubsection{Parity check matrix and public key}\label{paritycheckandpublickey} 
By Proposition \ref{paritycheckmatrix}, a parity check matrix for the skew Goppa code is
\[
H = \Big(\begin{matrix} \tovector(\sigma^{-j}(h_{i,j}) \eta_i) \end{matrix}\Big)_{\genfrac{}{}{0pt}{3}{0 \leq j \leq 4t-1}{0 \leq i \leq n-1}} \in \matrixspace{4tm \times n}{F}
\]
where \(h_i = \sum_{j=0}^{4t-1} h_{i,j} x^j\). 

Once \(H\) is computed, the public key is found by setting \(k = n - 4t\left\lfloor \frac{n}{8t} \right\rfloor\), \(r_H = \operatorname{rank}(H)\), and drawing a random full rank matrix \(A \in \matrixspace{(n-k-r_H) \times n}{F}\). The matrix \(H_{\mathrm{pub}}\) is formed by the non-zero rows of the reduced row echelon form of the block matrix \(\left(\begin{smallmatrix} H \\ \hline A \end{smallmatrix}\right)\). If \(H_{\mathrm{pub}}\) has fewer than \(n-k\) rows, we pick a new \(A\). This \(H_{\mathrm{pub}}\) defines randomly a linear subcode of \(\mathcal{C}\) of dimension \(k\). 

The generated items are separated into:
\begin{description}
\item[Parameters] \(t \ll n\), \(q = p^d\) and \(k = n - 4t\left\lfloor \frac{n}{8t} \right\rfloor\).
\item[Public Key] \(H_{\mathrm{pub}} \in \matrixspace{(n-k) \times n}{F}\). 
\item[Private Key] \(L\), \(\sigma\), \(\mathsf{E} = \{p_0, \dots, p_{n-1}\}\), \(\eta_0, \dots, \eta_{n-1}\), \(g\) and \(h_0, \dots, h_{n-1}\). 
\end{description}

\subsection{Encapsulation procedure: shared key derived by the sender}

We pick a random error vector, i.e. \(e \in F^n\) such that \(\weight(e) = t\), with corresponding error polynomial \(e(x) = \sum_{j=1}^t e_j x^{k_j}\), and \(0 \leq k_1 < k_2 < \cdots < k_t \leq n-1\). The sender easily derives a shared secret key from \(e\) by means of a fixed and publicly known hash function \(\mathcal{H}\). The cryptogram is the syndrome, i.e.
\[
c = e \transpose{H_{\mathrm{pub}}} \in F^{n-k}.
\]

\subsection{Decapsulation procedure: shared key derived by the receiver}

The receiver computes an arbitrary vector \(y \in F^n\) such that 
\[
c = y \transpose{H_{\mathrm{pub}}}
\]
Since \(H_{\mathrm{pub}}\) is in row reduced echelon form, this vector \(y\) is easily solved. Let \(y(x) = \sum_{i=0}^{n-1} y_i x^i \in R\). The adapted Algorithms \ref{Sug} and \ref{decodingfailure} can be applied to \(y(x)\) to successfully compute \(e\). Then the shared secret key can be retrieved by the receiver as \(\mathcal{H}(e)\). 

\begin{remark}
The original approach in \cite{McEliece:1978} can also be followed. To do this, compute a full rank generator matrix \(G\), for the left kernel of \(\transpose{H}\), and take a random non-singular matrix \(S \in \matrixspace{r \times r}{F}\) where \(r = \operatorname{rank}(G)\). Then \(G_{\mathrm{pub}}\) consists of the first \(k\) rows of \(SG\). The encryption procedure encrypts a word \(m \in F^k\) using a random error vector \(e \in F^n\) (with \(\weight(e) = t\)) to produce \(y = m G_{\mathrm{pub}} + e\). Decryption works by applying the decoding algorithm and extracting the message using a suitable right inverse of \(G_{\mathrm{pub}}\).
\end{remark}

\subsection{Security against generic decoding and choice of parameters}\label{sec:parameters}

An attacker who knows \(H_{\mathrm{pub}}\) and a cryptogram \(c\) has to find a vector \(e \in F^n\) of weight \(t\) such that \(c = e \transpose{H_{\mathrm{pub}}}\). If the structure of the secret code is not used, this is an instance of the syndrome decoding problem for a linear code of length \(n\) and dimension \(k\) over \(F = \field[q]\), and the best known algorithms to solve it are information set decoding (ISD) algorithms. In this paper we only take into account these generic attacks. Structural attacks, which would try to recover the skew Goppa structure from \(H_{\mathrm{pub}}\), and the speed-ups provided by quantum algorithms are not considered here.

We estimate the cost of ISD over \(\field[q]\) by means of the following algorithms, counting binary operations as in \cite[Section 5.3]{WegerGassnerRosenthal}, where each element of \(\field[q]\) is represented by \(\lceil \log_2 q \rceil\) bits.
\begin{itemize}
\item Prange's algorithm \cite{Prange:1962}, whose cost is given in \cite[Theorem 247]{WegerGassnerRosenthal}.
\item Stern's algorithm \cite{Stern:1989}, in the version over \(\field[q]\) due to Peters \cite{Peters:2010}. Its cost is given in \cite[Theorem 249]{WegerGassnerRosenthal}, and we minimize it over the weight \(v\) of each half of the information set and the length \(\ell\) of the collision window, with \(m_1 = \lfloor k/2 \rfloor\).
\item A \(q\)-ary version of the algorithm of May, Meurer and Thomae (MMT) \cite{MMT:2011} with a tree of depth two. The error is required to have weight \(p\) on an information set enlarged by \(\ell\) positions, with weight \(p/2\) on each of its two halves, and weight \(t-p\) on the remaining \(n-k-\ell\) positions, so that an iteration succeeds with probability
\[
\binom{(k+\ell)/2}{p/2}^{2}\binom{n-k-\ell}{t-p}\binom{n}{t}^{-1}.
\]
The restriction \(x\) of the error to the enlarged information set is written as \(x = y_1 + y_2\), where each \(y_i\) has weight \(p/4\) on each half, so that \(x\) admits \(\binom{p/2}{p/4}^2\) such representations. The candidates for \(y_1\) and for \(y_2\) are obtained by merging two lists of \(\binom{(k+\ell)/2}{p/4}(q-1)^{p/4}\) vectors on \(\ell_1\) coordinates of the syndrome, with random targets, and the two resulting lists are merged on the remaining \(\ell - \ell_1\) coordinates. If \(q^{\ell_1}\) exceeds the number of representations, the tree is built \(q^{\ell_1}\binom{p/2}{p/4}^{-2}\) times on average. The costs of building and merging the lists and of checking the final candidates are counted as in \cite[Theorem 249]{WegerGassnerRosenthal}, the cost of memory is not taken into account, and the total cost is minimized over \(p\), \(\ell\) and \(\ell_1\).
\end{itemize}
The NIST security categories 1, 3 and 5 require that any attack needs at least the computational resources of a key search on AES-128, AES-192 and AES-256, respectively, which NIST estimates as \(2^{143}\), \(2^{207}\) and \(2^{272}\) classical gates \cite{NIST:2016}. We say that a set of parameters reaches one of these categories if both the Stern and the MMT estimates are at least the corresponding exponent. For comparison, the same estimates give \(146.3\) and \(143.4\) bits, respectively, for the parameter set mceliece348864 of Classic McEliece \cite{ClassicMcEliece:2020}, which is proposed for category 1. For mceliece460896 and mceliece6688128, proposed for categories 3 and 5, they give \(188.0\) and \(184.4\) bits, and \(262.8\) and \(256.3\) bits. So our criterion, which ignores the cost of memory, is more demanding than the one used there.

For \(q = 2^4, 2^6, 2^8\) and each category, we have run over the lengths \(512 \leq n \leq 16384\) in steps of \(128\), refined with steps of \(32\) around the best value, and, for each \(n\), we have taken the smallest \(t\) such that \eqref{mdeltarestrictions_quad} has a solution and the category is reached, with \(k = n - 4t\left\lfloor \frac{n}{8t}\right\rfloor\). Among them, we have chosen the pair \((n,t)\) with the smallest public key. Since \(H_{\mathrm{pub}}\) is in reduced row echelon form, it can be stored as a systematic matrix, so that the public key has \(d(n-k)k\) bits. The resulting parameters are collected in Table \ref{tab:parameters}.

\begin{table}[t]
\centering
\small
\caption{Parameters of the cryptosystem reaching the NIST security categories 1, 3 and 5 ($2^{143}$, $2^{207}$ and $2^{272}$ classical gates), with $k = n - 4t\lfloor n/(8t)\rfloor$. The cost of information set decoding is given as $\log_2$ of the number of binary operations. The column $\#s$ is the number of admissible automorphisms $\sigma = \tau^s$.}
\label{tab:parameters}
\begin{tabular}{rrrrrrrrrrrr}
\toprule
Cat. & $q$ & $n$ & $t$ & $k$ & $k/n$ & $(m,\delta)$ & $\#s$ & Prange & Stern & MMT & public key \\
\midrule
1 & $2^{4}$ & 2848 & 90 & 1768 & 0.62 & $(3,6)$ & 1 & 165.3 & 143.4 & 143.3 & 955\,kB \\
3 & $2^{4}$ & 5728 & 144 & 3424 & 0.60 & $(4,8)$ & 1 & 232.3 & 207.4 & 207.9 & 3944\,kB \\
5 & $2^{4}$ & 7680 & 193 & 4592 & 0.60 & $(4,8)$ & 1 & 299.4 & 272.1 & 273.2 & 7090\,kB \\
\midrule
1 & $2^{6}$ & 1888 & 79 & 1256 & 0.67 & $(2,6)$ & 1 & 164.6 & 144.1 & 143.7 & 595\,kB \\
3 & $2^{6}$ & 2816 & 121 & 1848 & 0.66 & $(2,6)$ & 1 & 230.6 & 207.4 & 207.1 & 1342\,kB \\
5 & $2^{6}$ & 3776 & 159 & 2504 & 0.66 & $(2,6)$ & 1 & 297.5 & 272.4 & 272.1 & 2389\,kB \\
\midrule
1 & $2^{8}$ & 1824 & 77 & 1208 & 0.66 & $(2,8)$ & 1 & 160.9 & 143.6 & 143.0 & 744\,kB \\
3 & $2^{8}$ & 2784 & 117 & 1848 & 0.66 & $(2,8)$ & 1 & 228.7 & 208.3 & 207.8 & 1730\,kB \\
5 & $2^{8}$ & 3744 & 157 & 2488 & 0.66 & $(2,8)$ & 1 & 295.9 & 273.5 & 273.0 & 3125\,kB \\
\bottomrule
\end{tabular}
\end{table}

In all cases, the optimal choices are \(v = 2\) or \(3\) for Stern's algorithm and \(p = 4\) or \(8\) for MMT, and both estimates differ by at most \(1.1\) bits. Hence, for these fields and code rates, the representation technique does not give a significant advantage over Stern's algorithm.

For each set of parameters there is exactly one pair \((m,\delta)\) satisfying \eqref{mdeltarestrictions_quad}, and \(\delta = dm/2\). Therefore, there is exactly one admissible automorphism, namely \(\sigma = \tau^{dm/2}\), of order \(\mu = 2\), and \(s = \delta\). This is explained by the constraints: the condition \(m \leq \frac{n}{8t}\) forces \(m\) to be small (\(2 \leq m \leq 4\)), and then the bound \eqref{nboundedbymdelta_quad} can only be satisfied with the largest proper divisor \(\delta = dm/2\) of \(dm\).

The smallest public keys are obtained over \(\field[2^6]\), with \(595\)\,kB, \(1342\)\,kB and \(2389\)\,kB for categories 1, 3 and 5. They are between \(2.3\) and \(2.6\) times larger than the public keys of mceliece348864, mceliece460896 and mceliece6688128, which have \(261\)\,kB, \(524\)\,kB and \(1045\)\,kB \cite{ClassicMcEliece:2020}. The main reason is the redundancy of quadratic skew Goppa codes: since \(\deg g = 4t\), each correctable error requires \(4m\) parity check equations over \(F\).

\section{Experimental results}\label{experiments}

We have implemented the key generation and the decoding procedure of Section \ref{classicalMcEliece} in SageMath \cite{sage}, and we have run two experiments for the nine sets of parameters of Table \ref{tab:parameters}. As explained in Section \ref{sec:parameters}, each of them admits a single choice of \((m,s)\), with \(s = \delta = dm/2\) and \(\mu = 2\). Since \(\left\lfloor 4t/\mu \right\rfloor = 2t \neq 2\), the condition \(\gcrd{p_i,g} = 1\) holds automatically, and we have taken \(\eta_0 = \dots = \eta_{n-1} = 1\). The SageMath notebooks used to compute Tables \ref{tab:parameters}, \ref{tab:search} and \ref{tab:decoding} are available from the authors. 

\begin{table}[t]
\centering
\small
\caption{Number of random monic quadratic candidates generated to obtain $n$ left $P$--independent irreducible positional polynomials (10 searches per configuration). The last column is the mean predicted by the model of Section~\ref{sec:searchexp}.}
\label{tab:search}
\begin{tabular}{rrrrrrrrrrr}
\toprule
$q$ & Cat. & $n$ & $t$ & $m$ & $\delta$ & $s$ & $n/n_{\max}$ & candidates (mean $\pm$ sd) & dependent & model \\
\midrule
$2^{4}$ & 1 & 2848 & 90 & 3 & 6 & 6 & $0.706$ & $7814.1 \pm 150.4$ & 978.2 & 7746.7 \\
$2^{4}$ & 3 & 5728 & 144 & 4 & 8 & 8 & $0.088$ & $11597.2 \pm 106.4$ & 25.9 & 11546.6 \\
$2^{4}$ & 5 & 7680 & 193 & 4 & 8 & 8 & $0.118$ & $15449.7 \pm 146.6$ & 63.4 & 15544.7 \\
\midrule
$2^{6}$ & 1 & 1888 & 79 & 2 & 6 & 6 & $0.468$ & $4334.1 \pm 48.3$ & 238.8 & 4312.0 \\
$2^{6}$ & 3 & 2816 & 121 & 2 & 6 & 6 & $0.698$ & $7564.1 \pm 138.8$ & 917.1 & 7581.0 \\
$2^{6}$ & 5 & 3776 & 159 & 2 & 6 & 6 & $0.937$ & $15795.0 \pm 298.1$ & 3974.5 & 15694.0 \\
\midrule
$2^{8}$ & 1 & 1824 & 77 & 2 & 8 & 8 & $0.028$ & $3680.2 \pm 56.8$ & 0.6 & 3660.2 \\
$2^{8}$ & 3 & 2784 & 117 & 2 & 8 & 8 & $0.043$ & $5556.3 \pm 74.4$ & 3.0 & 5597.9 \\
$2^{8}$ & 5 & 3744 & 157 & 2 & 8 & 8 & $0.057$ & $7545.2 \pm 88.8$ & 8.3 & 7536.1 \\
\bottomrule
\end{tabular}
\end{table}

\begin{table}[t]
\centering
\small
\caption{Decoding failures of Algorithm~\ref{Sug} for random error vectors of weight $t$. The upper bound is the upper end of the two-sided $95\%$ Clopper--Pearson interval for the failure probability.}
\label{tab:decoding}
\begin{tabular}{rrrrrrrrrrr}
\toprule
$q$ & Cat. & $n$ & $t$ & $m$ & $\delta$ & $s$ & trials & failures & $95\%$ upper bound & incorrect \\
\midrule
$2^{4}$ & 1 & 2848 & 90 & 3 & 6 & 6 & 1000 & 0 & $3.7 \cdot 10^{-3}$ & 0 \\
$2^{4}$ & 3 & 5728 & 144 & 4 & 8 & 8 & 1000 & 0 & $3.7 \cdot 10^{-3}$ & 0 \\
$2^{4}$ & 5 & 7680 & 193 & 4 & 8 & 8 & 1000 & 0 & $3.7 \cdot 10^{-3}$ & 0 \\
\midrule
$2^{6}$ & 1 & 1888 & 79 & 2 & 6 & 6 & 1000 & 0 & $3.7 \cdot 10^{-3}$ & 0 \\
$2^{6}$ & 3 & 2816 & 121 & 2 & 6 & 6 & 1000 & 0 & $3.7 \cdot 10^{-3}$ & 0 \\
$2^{6}$ & 5 & 3776 & 159 & 2 & 6 & 6 & 1000 & 0 & $3.7 \cdot 10^{-3}$ & 0 \\
\midrule
$2^{8}$ & 1 & 1824 & 77 & 2 & 8 & 8 & 1000 & 0 & $3.7 \cdot 10^{-3}$ & 0 \\
$2^{8}$ & 3 & 2784 & 117 & 2 & 8 & 8 & 1000 & 0 & $3.7 \cdot 10^{-3}$ & 0 \\
$2^{8}$ & 5 & 3744 & 157 & 2 & 8 & 8 & 1000 & 0 & $3.7 \cdot 10^{-3}$ & 0 \\
\bottomrule
\end{tabular}
\end{table}

\subsection{Search of positional polynomials}\label{sec:searchexp}

Table \ref{tab:search} reports the number of random monic quadratic polynomials of \(R\) that have to be generated in the search of Section \ref{LeftPindependentset} until \(n\) irreducible left \(P\)--independent positional polynomials are found. For each set of parameters we have repeated the search \(10\) times. 
The column \(n/n_{\max}\) gives the ratio between the length and the bound \(n_{\max} = \frac{p^{2\delta}-p^\delta}{2}\mu\) of Theorem \ref{maxPindependent}. The column \emph{candidates} gives the mean and the standard deviation of the number of generated polynomials, and the column \emph{dependent} gives the mean number of irreducible candidates which were discarded because they were not left \(P\)--independent from the previously chosen ones. The remaining discarded candidates are reducible.

In the implementation, left \(P\)--independence is tested separately for each bound. By Lemma \ref{centralPindependent} and Proposition \ref{unionPindependent}, a set of irreducible polynomials is left \(P\)--independent if and only if, for each bound \(b\), the subset of polynomials with bound \(b\) is left \(P\)--independent. Hence it is enough to keep, for each bound, the least common left multiple of the polynomials already chosen with that bound, whose degree is at most \(2\mu\). The acceptance criterion is the same as in Section \ref{LeftPindependentset}, so the number of candidates is not affected, while the cost of each test no longer depends on \(n\).

The column \emph{model} is the mean predicted by the following probabilistic model, estimated by simulation. A random monic quadratic polynomial is irreducible with probability
\[
\pi = \frac{p^\delta(p^{2\delta\mu}-1)}{2(p^\delta+1)\, p^{2dm}},
\]
by Proposition \ref{numquad}. Since every monic irreducible quadratic polynomial of \(Z(R)\) has the same number \([\mu]_Q\) of monic irreducible right divisors, where \(Q = p^{2\delta}\), the bound of a random irreducible candidate is uniformly distributed among the \(\frac{p^{2\delta}-p^\delta}{2}\) possible bounds. Let \(b\) be one of them. By the proof of Proposition \ref{irreducibledecomposition}, \(R/Rb \cong D^{\mu \times \mu}\) with \(D \cong Z(R)/Z(R)b\), a field with \(Q\) elements. The monic irreducible right divisors \(f\) of \(b\) correspond to the maximal left ideals \(Rf/Rb\), that is, to the hyperplanes of \(D^\mu\), and least common left multiples correspond to intersections. Therefore, if \(j\) left \(P\)--independent polynomials with bound \(b\) have already been chosen, a new irreducible candidate with bound \(b\) is not left \(P\)--independent from them with probability \([j]_Q/[\mu]_Q\), the proportion of hyperplanes containing a subspace of codimension \(j\). In particular, it is always rejected when \(j = \mu\).

Since \(\pi \approx \frac{1}{2}\), about \(2n\) candidates are needed when \(n\) is far from \(n_{\max}\), as happens over \(\field[2^8]\) and for categories 3 and 5 over \(\field[2^4]\). Over \(\field[2^6]\), and for category 1 over \(\field[2^4]\), the length is a large fraction of \(n_{\max}\), up to \(n/n_{\max} \approx 0.94\) for category 5 over \(\field[2^6]\). In this case, almost every bound has to be used twice, and the model predicts about \(4n\) candidates, roughly a quarter of which are rejected because they are not left \(P\)--independent. As it can be seen in Table \ref{tab:search}, the empirical results fit the prediction.

\subsection{Decoding failures}

Table \ref{tab:decoding} reports, for each set of parameters, the result of decoding \(1000\) random error vectors of weight exactly \(t\). 

The decoder only depends on the syndrome polynomial, which in turn only depends on the error: if \(y = c + e\) with \(c \in \mathcal{C}\), then \(s - \sum_{i} h_i \eta_i e_i\) belongs to \(Rg\) by \eqref{eq:syndromeanderrors} and has degree smaller than \(\deg g\), so it is zero. Therefore we have computed the syndrome directly from \(e\). We have also checked the whole encapsulation and decapsulation procedures, with the public key \(H_{\mathrm{pub}}\), for a few error vectors in each case.

The column \emph{failures} counts the error vectors for which the output of Algorithm \ref{Sug} is not the error locator, i.e. those for which the criterion of Proposition \ref{criterion} fails and Algorithm \ref{decodingfailure} is needed. The column \emph{\(95\%\) upper bound} gives the upper end of the two-sided \(95\%\) Clopper--Pearson confidence interval for the probability of such a failure. When no failure is observed in \(N\) trials, this bound is \(1 - 0.025^{1/N} \approx 3.69/N\). The column \emph{incorrect} counts the error vectors which were not correctly recovered after applying Algorithm \ref{decodingfailure} when needed. Although decoding failures can happen, in all our tests no one has been found, as it can be observed in Table \ref{tab:decoding}.

\section{Conclusions}\label{conclusions}

We have extended skew differential Goppa codes by replacing evaluation points with positional polynomials of arbitrary degree, subject to left \(P\)--independence. For irreducible quadratic positional polynomials over finite fields we have determined the maximal length of the codes, and we have counted the monic irreducible quadratic skew polynomials, which governs the random search of positional polynomials. The codes are decoded through a non-commutative key equation by the left extended Euclidean algorithm, together with a criterion that detects decoding failures and a procedure that recovers the error locator when they occur. Based on these codes, we have designed a Niederreiter-type key encapsulation mechanism and we have proposed parameters for the NIST security categories 1, 3 and 5 with respect to information set decoding. With these parameters, the experiments confirm the probabilistic model of the search of positional polynomials and show that decoding failures are rare. 

The analysis of structural attacks on quadratic skew Goppa codes, the effect of quantum algorithms, and the use of positional polynomials of higher degree are left for future work.

\section*{Acknowledgments}
The authors used Claude (Claude Opus 5.5, Anthropic) as an assistant during the preparation of this article. It was used to check mathematical content, to assist in the correct use of English language, to adapt and debug previous author's SageMath code, and to adapt the manuscript to the IEEE format. All the content generated with this tool, including the code and the numerical results, has been reviewed, verified and edited by the authors, who take full responsibility for it.

\providecommand{\bysame}{\leavevmode\hbox to3em{\hrulefill}\thinspace}
\providecommand{\MR}{\relax\ifhmode\unskip\space\fi MR }
\providecommand{\MRhref}[2]{%
  \href{http://www.ams.org/mathscinet-getitem?mr=#1}{#2}
}
\providecommand{\href}[2]{#2}

\end{document}